\documentclass[prd,twocolumn,superscriptaddress,nofootinbib,floatfix]{revtex4-2}
\usepackage[T1]{fontenc}
\usepackage[utf8]{inputenc}
\usepackage{amsmath,amssymb,amsthm,booktabs,graphicx,xcolor}
\usepackage[colorlinks=true,linkcolor=blue!50!black,citecolor=blue!50!black,urlcolor=blue!50!black]{hyperref}
\usepackage{enumitem}
\usepackage{orcidlink}
\setlist{leftmargin=*,itemsep=1pt,topsep=3pt}
\newtheorem{proposition}{Proposition}
\newtheorem{corollary}[proposition]{Corollary}
\begin{document}
\title{What Can Test $\kappa(R,T)$ Gravity: Degeneracy, Exchange and Saturation}
\author{Gin\'es R. P\'erez Teruel\,\orcidlink{0000-0001-8363-1366}}
\email{gines.landau@gmail.com}
\affiliation{Consejer\'{\i}a de Desarrollo Educativo y Formaci\'on Profesional, Junta de Andaluc\'{\i}a, Huelva, Spain}
\begin{abstract}
In $\kappa(R,T)$ gravity the gravitational coupling becomes a function of the curvature scalar and of the trace of the energy--momentum
tensor. We show that every perfect-fluid solution is locally, and branch by branch, a solution of general relativity with relabelled matter, so that
compact stars, wormholes, gravastars and cosmologies built on a single regular branch do not distinguish the theory. Unlike in Rastall's
theory the equivalence is not global: the map from physical to effective matter saturates, folds and vanishes on critical surfaces.
These loci, the energy exchange between matter and the induced source, and matter whose equation of state is known independently of
gravity are the three channels through which the theory is observable. For the natural closures of the exchange, CMB spectral
distortions and the baryon-to-photon ratio force the logarithmic slope $d\ln\kappa/d\ln T$ to $\lesssim10^{-5}$ at cosmological densities. In the linear
model, with $\lambda>0$, two-solar-mass neutron stars require the fold density to exceed $(3.1$--$4.6)\times10^{14}\,\mathrm{g\,cm^{-3}}$ over equations of state and anisotropy, and tidal deformabilities $\rho_f\gtrsim8\times10^{14}\,\mathrm{g\,cm^{-3}}$. Saturation caps the gravitating density of vacuum-like matter at $\rho_f/8$, so regular black holes
with matter cores have a minimum mass $M_*\simeq21\,M_\odot(\rho_f/3.3\times10^{14}\,\mathrm{g\,cm^{-3}})^{-1/2}$ and, for Hayward cores,
a minimum ringdown deviation. The normalized trace anomaly is invariant, which makes the comparison with chiral effective field theory
a direct test. If the coupling stays linear up to the plasma fold and $\rho_f$ lies in the window $(0.8$--$2)\times10^{15}\,\mathrm{g\,cm^{-3}}$ where neutron-star deviations are visible, the plasma phase connected to today began below $\simeq0.23$~GeV.
\end{abstract}
\maketitle

\section{Introduction}
\label{sec:intro}

$\kappa(R,T)$ gravity replaces the Einstein coupling $\kappa_0=8\pi G$ by a function of the curvature scalar and of the trace of the
energy--momentum tensor,
\begin{equation}
 G_{\mu\nu}-\Lambda g_{\mu\nu}=\kappa(R,T)\,T_{\mu\nu},\qquad \nabla^\mu\!\left(\kappa\,T_{\mu\nu}\right)=0 ,
 \label{eq:krt}
\end{equation}
and was proposed as the gravitational analogue of Maxwell's displacement current: the source of the geometry is the matter together with
the response it induces \cite{Teruel2018}. The second relation follows from the twice-contracted Bianchi identity; it is a consistency condition on the
pair (coupling, matter), not an independent conservation law for $T_{\mu\nu}$.

The theory has since been applied to cosmology, compact stars, wormholes and gravastars. In cosmology it has been used to model the transition to late-time acceleration with an assumed expansion law \cite{AhmedPradhan2022}, to construct homogeneous scenarios
\cite{DixitPradhanChaubey2022} and to study the thermodynamics of the accelerated phase \cite{DixitGuptaPradhanBeesham2023}. Compact
stars were built in Refs.~\cite{TeruelSinghRahamanChowdhury2022,TaserDogru2023}, traversable wormholes in
Refs.~\cite{SarkarEtAl2022,SinghEtAl2024}, and gravastars in Ref.~\cite{TeruelEtAl2024gravastar}. The surfaces on which the coupling
vanishes, $\kappa=0$, were analysed in Ref.~\cite{Teruel2026critical}: they screen the source, separate an attractive from a repulsive sector, and obstruct a global identification of the theory with general relativity.

The framework was formulated at the level of the field equations \cite{Teruel2018}, and the absence of an action was the main objection
to it. An extended action with an adjoint multiplier field, due to Chen \cite{Chen2026}, reproduces Eq.~\eqref{eq:krt} from a local
variational principle, and makes precise the constitutive reading of the theory \cite{Teruel2026Chen}. Writing $\kappa=\kappa_0(1+\chi_g)$,
the field equations become those of general relativity with matter and an induced source,
\begin{gather}
 G_{\mu\nu}-\Lambda g_{\mu\nu}=\kappa_0\bigl(T_{\mu\nu}+T^{\rm env}_{\mu\nu}\bigr),\nonumber\\
 T^{\rm env}_{\mu\nu}=\chi_gT_{\mu\nu},\qquad \chi_g=\frac{\kappa}{\kappa_0}-1,
 \label{eq:medium}
\end{gather}
in which the scalar $\chi_g$ plays the role of a nonlinear gravitational susceptibility and $T^{\rm env}_{\mu\nu}$ that of an induced,
polarization-like stress. Only the total source is conserved, $\nabla^\mu(T_{\mu\nu}+T^{\rm env}_{\mu\nu})=0$: matter exchanges energy with
the induced sector, and for dust the conserved current is the dressed number $(1+\chi_g)\,nu^\mu$, the counterpart of free plus bound
charge. The analogy is with the material part of Maxwell's displacement current, the polarization current. The local response of the source to a change of the matter, at fixed metric, is the tensorial differential susceptibility
\begin{gather}
 \delta(\kappa T_{\mu\nu})=\mathcal K_{\mu\nu}{}^{\alpha\beta}\,\delta T_{\alpha\beta},\nonumber\\
 \mathcal K_{\mu\nu}{}^{\alpha\beta}=\kappa\,\delta^\alpha_{(\mu}\delta^\beta_{\nu)}+\kappa_T\,T_{\mu\nu}g^{\alpha\beta},\nonumber\\
 \det\mathcal K=\kappa^9(\kappa+T\kappa_T):
 \label{eq:susceptibility}
\end{gather}
for $T\neq0$ the nine traceless directions respond with $\kappa$, and the direction of $T_{\mu\nu}$ with $\kappa+T\kappa_T$. In this language critical
surfaces $\kappa=0$ are total screening ($\chi_g=-1$), the repulsive sector $\kappa<0$ is over-screening, and the fold of dust, where
$\kappa+T\kappa_T$ vanishes, is saturation of the medium; for $\kappa>0$ the same structure excludes bounces in flat FLRW. The two
responses have further consequences: including the curvature, the trace response has the saturation as its zeros and the branch points
of the $R$-dependence as its poles (Sec.~\ref{sec:degeneracy}); a traceless source, such as radiation, leaves $\kappa=\kappa_0$, so the
background is that of general relativity in vacuum and in a radiation era, although perturbations carrying trace still feel $\kappa_T$
(Sec.~\ref{sec:exchange}); and compression and shear are relabelled differently: the local propagation of shear is invariant, whereas that of compression is modified, which offers a way to break the degeneracy with the equation of state (Sec.~\ref{sec:discussion}). The reading is a
change of description, not a microscopic model of the medium. It organizes the phenomenology of this work: the three channels of
Sec.~\ref{sec:channels} are the exchange with the induced sector, the degeneracies of the constitutive map, and matter whose response is
known independently of gravity.

The comparison with electrodynamics in matter is close (Table~\ref{tab:maxwell}). In a linear dielectric Gauss's law reads
$\nabla\!\cdot[\varepsilon_0(1+\chi_e)\mathbf E]=\rho_{\rm free}$, and the induced bound charge $\rho_{\rm bound}=-\nabla\!\cdot\mathbf P$
supplements the free one; in $\kappa(R,T)$ gravity $\chi_g$ multiplies the source rather than the field, and the induced stress
$T^{\rm env}_{\mu\nu}$ supplements the matter stress. In both theories a differential identity on the field side forces the total source
to be conserved: charge continuity follows from the Ampère--Maxwell law, and conservation of $T+T^{\rm env}$ from the Bianchi identity.
The difference is that free and bound charge are conserved separately, whereas matter and the induced sector are conserved only
together and exchange energy, as in a medium that captures and releases charge. The saturation of the medium at the fold has its counterpart in dielectric saturation, where the differential response $\partial P/\partial E$ vanishes; here it is the response along the trace, $\partial(\kappa T)/\partial T=\kappa+T\kappa_T$, that vanishes. Unlike the polarization, which approaches its saturation value asymptotically, $\kappa T$ reaches a maximum and decreases beyond it, so the fold is stronger than a saturation. Total screening at $\kappa=0$ corresponds to a vanishing permittivity.

\begin{table}[t]
\centering\small
\caption{Constitutive analogy between electrodynamics in matter and $\kappa(R,T)$ gravity \cite{Teruel2026Chen}.}
\label{tab:maxwell}
\setlength{\tabcolsep}{3pt}
\begin{tabular}{@{}lll@{}}
\toprule
 & Dielectric & $\kappa(R,T)$ gravity\\
\midrule
Coupling & $\varepsilon_0(1+\chi_e)$ & $\kappa_0(1+\chi_g)$\\
Induced source & $-\nabla\!\cdot\mathbf P$ & $\chi_gT_{\mu\nu}$\\
Identity & Amp\`ere--Maxwell & Bianchi\\
Conservation & separate & joint, with exchange\\
Conserved charge & $Q_{\rm free}$, $Q_{\rm bound}$ & $(1+\chi_g)\,nu^\mu$ (dust)\\
Screening & $\varepsilon\to0$ & $\kappa=0$\\
Saturation & $\partial P/\partial E\to0$ & $\kappa+T\kappa_T=0$ (fold)\\
Medium & dipoles & not specified\\
\bottomrule
\end{tabular}
\end{table}

$\kappa(R,T)$ belongs to the class of theories in which matter couples to geometry through its own stress tensor. Rastall's theory
\cite{Rastall1972} is the simplest member, linear in $T_{\mu\nu}$ with constant coefficients, and its equivalence to general relativity with relabelled matter
\cite{Visser2018}, disputed in Ref.~\cite{DarabiEtAl2018}, is the prototype of the question studied here. Eddington-inspired Born--Infeld gravity
\cite{BanadosFerreira2010} is general relativity with a coupling algebraic in $T_{\mu\nu}$ and is degenerate with a modification of the
equation of state of matter \cite{DelsateSteinhoff2012}, a result extended to theories with auxiliary fields in Ref.~\cite{PaniSotiriouVernieri2013}. $f(R,T)$ gravity \cite{HarkoEtAl2011} differs in origin, being defined by an action
with an explicit matter Lagrangian, but shares the non-conservation of $T_{\mu\nu}$, whose cosmological consequences for nonminimally
coupled theories have been bounded by nucleosynthesis and the cosmic microwave background \cite{AvelinoAzevedo2018,AzevedoAvelino2018}.

\paragraph{The problem.}
Most applications construct a solution of the field equations and report how its properties depend on the coupling. We show that such
solutions are, generically, solutions of general relativity in which the matter has been relabelled, as in the case of Rastall's theory
\cite{Rastall1972,Visser2018}. Their consistency is not in question; the question is which of their observables can distinguish the
theory. The equivalence is, however, subtler than in Rastall's case. It holds locally and branch by branch, on the regions of matter space
where the map from physical to effective matter is invertible, and fails globally at saturation, folds and critical surfaces
(Sec.~\ref{sec:degeneracy}). Most constructions in the literature, including compact stars by the present author
\cite{TeruelSinghRahamanChowdhury2022}, lie on a single regular branch, which is why they are degenerate; gravastar interiors
\cite{TeruelEtAl2024gravastar} are vacuum-like and, in the linear model, subject to the saturation bound of Sec.~\ref{sec:saturation},
and wormholes \cite{SinghEtAl2024} are built with the undivided law $\nabla^\mu(\kappa T_{\mu\nu})=0$, so they are degenerate on a
regular branch unless the matter is also required to obey $\nabla^\mu T_{\mu\nu}=0$, in which case the exchange condition
$T_{\mu\nu}\nabla^\mu\kappa=0$ of Sec.~\ref{sec:channels} applies. The content of the theory lies at the boundaries of the branches.

\begin{figure*}[t]
\centering
\includegraphics{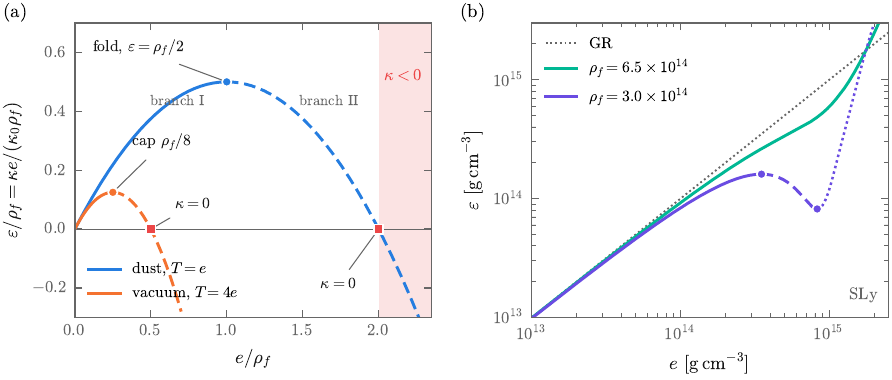}
\caption{Folds and saturation in the linear model. (a) Gravitating density $\varepsilon=\kappa e/\kappa_0$ for dust and vacuum energy.
Branch I is regular; at the fold the map $e\mapsto\varepsilon$ ceases to be injective, branch II (dashed) maps onto the same effective
densities, and the coupling vanishes on the critical surface ($e=2\rho_f$ for dust, $\rho_f/2$ for vacuum), beyond which $\kappa<0$
(shaded for dust). Dust gravitates at most $\rho_f/2$ and vacuum energy at most $\rho_f/8$. (b) The same map for the SLy equation of
state: for $\rho_f=3.0\times10^{14}\,\mathrm{g\,cm^{-3}}$ the fold lies inside the equation of state and a second turning point at
$e\simeq8\times10^{14}$ starts a third branch (dotted). For $6.5\times10^{14}$ the map is invertible. Above $e\simeq1.8\times10^{15}$,
where $p>e/3$, the trace is negative and $\varepsilon>e$.}
\label{fig:fold}
\end{figure*}

\begin{figure*}[t]
\centering
\includegraphics[width=\textwidth]{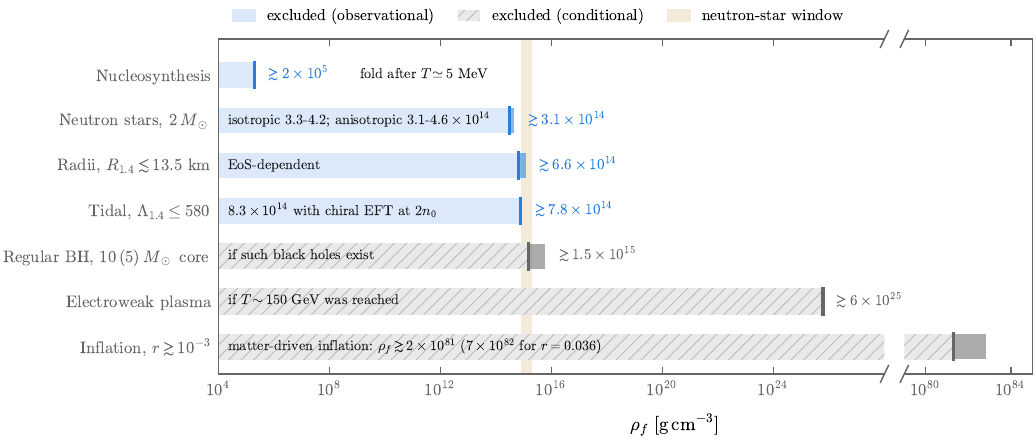}
\caption{Lower bounds on the fold density $\rho_f$ of the linear model. Shaded bars are excluded; the bold tick marks the weakest bound
and the darker segment its range (over equations of state and anisotropy for neutron stars, with $c_s^2(2n_0)\geq0.10$ for the tidal
bound, from $10$ to $5\,M_\odot$ for black holes and from $r=10^{-3}$ to $0.036$ for inflation). Hatched bars are conditional: they hold
under the stated assumption (regular black holes with matter cores exist; the universe reached the electroweak scale; inflation was
matter-driven with $r\gtrsim10^{-3}$). The vertical band is the neutron-star window $(0.8$--$2)\times10^{15}\,\mathrm{g\,cm^{-3}}$,
below which the linear model is excluded and above which the neutron-star shifts fall below current precision.}
\label{fig:bounds}
\end{figure*}

\paragraph{The linear model and the fold density $\rho_f$.}
Most applications use the linear coupling $\kappa(T)=\kappa_0-\lambda T$. Its single free parameter $\lambda$ has no direct physical
reading, so for $\lambda>0$, the case studied here, we trade it for a density,
\begin{equation}
 \kappa(T)=\kappa_0\Bigl(1-\frac{T}{2\rho_f}\Bigr),\qquad \rho_f=\frac{\kappa_0}{2\lambda}.
\end{equation}
For $\lambda<0$ there is no fold for $T>0$ and stars become more compact; that sign is left aside.
For dust ($T=\rho$) the gravitating density $\varepsilon=\kappa\rho/\kappa_0=\rho(1-\rho/2\rho_f)$ reaches its maximum at $\rho=\rho_f$
(Fig.~\ref{fig:fold}). Beyond this fold a larger physical density produces a smaller gravitational source, and the map from physical to
effective matter ceases to be invertible. The coupling vanishes at $\rho_c=2\rho_f$; for dust the theory then reproduces the effective Friedmann equation of
loop quantum cosmology \cite{AshtekarPawlowskiSingh2006} with critical density $\rho_c$, although the two obey different conservation laws \cite{Teruel2026Chen}. In the polarizable-medium reading, $\rho_f$ is
the density at which the medium saturates. The fold density organizes the phenomenology for three reasons.
\begin{enumerate}
\item \emph{It sets the scale of all departures from general relativity.} Corrections are of order $\rho/\rho_f$.
\item \emph{It controls the distinctive physics for every kind of matter.} For realistic nuclear matter a fold exists only if
$2e-3p-3e c_s^2$ reaches $2\rho_f$; for vacuum energy ($T=4\rho$) the fold is at $\rho_f/4$ and the gravitating density never exceeds
$\rho_f/8$.
\item \emph{Every observational bound becomes a lower bound on $\rho_f$.} Neutron stars, stellar radii and tidal deformabilities, the
early-universe plasma, inflation and regular black holes can thus be compared on one axis (Fig.~\ref{fig:bounds}, Table~\ref{tab:bounds}).
\end{enumerate}
For a general $\kappa(R,T)$ the role of $\rho_f$ is played by the density at which $\kappa(T)T$ ceases to be monotonic; the cosmological
bounds of Sec.~\ref{sec:exchange} constrain instead the local slope $n=d\ln\kappa/d\ln T$ at low density.

\paragraph{The criterion.}
An observable tests $\kappa(R,T)$ only if it depends on something the relabelling cannot absorb. There are three such channels
(Sec.~\ref{sec:channels}): the energy exchange between matter and the induced source, the loci where the map from physical to effective
matter fails to be invertible, and matter whose equation of state is known independently of gravity.

\paragraph{Outline.}
Section~\ref{sec:degeneracy} proves the degeneracy theorem and locates the content of the theory at saturation, folds and critical
surfaces, a fold always preceding a critical surface. Section~\ref{sec:channels} defines the three channels. Section~\ref{sec:exchange}
bounds the exchange: for the natural closures the coupling is flat at cosmological densities to $10^{-5}$, and to $2\times10^{-7}$ if the
medium creates matter. Section~\ref{sec:saturation} treats folds and saturation: neutron stars, with bounds up to
$4.6\times10^{14}\,\mathrm{g\,cm^{-3}}$ for anisotropic matter; the early-universe plasma and the maximum temperature it implies
(Fig.~\ref{fig:plasma}); and the cap on vacuum-like matter, with the minimum mass, core size and ringdown deviation of regular black holes
(Fig.~\ref{fig:bh}). Section~\ref{sec:eos} shows that the theory acts on the equation of state only by relabelling densities and derives
the tidal bound (Fig.~\ref{fig:tidal}), at which matter at saturation density gravitates about 16\% less than its energy.
Section~\ref{sec:discussion} discusses which couplings survive, the role of the closure, and a checklist that separates the
reparametrized content of a construction from its testable content.

\section{The degeneracy theorem}
\label{sec:degeneracy}

We write $\rho$ for the energy density of a generic fluid and $e$ for that of nuclear matter and of the plasma; temperatures always carry
a subscript ($T_\gamma$, $T_f$, $T_{\max}$, $T_{\rm rh}$), and $T$ alone is the trace.

\begin{proposition}[Geometric degeneracy]
\label{prop:degeneracy}
For a fluid with $p=P(\rho)$, define $\varepsilon=\kappa\rho/\kappa_0$, $\pi=\kappa p/\kappa_0$. Then, on any interval of $\rho$ on which $1+\kappa_RT\neq0$ and $\rho\mapsto\varepsilon$ is invertible, $(g,u,\varepsilon,\pi)$ solves general relativity with a perfect fluid of effective
equation of state $\pi=\Pi(\varepsilon)$, obtained by eliminating $\rho$ from
$\varepsilon=\kappa(R,\rho-3P)\rho/\kappa_0$, $\pi=\kappa(R,\rho-3P)P/\kappa_0$, with $R=-\kappa_0(\varepsilon-3\pi)-4\Lambda$.
Conversely, every such solution of general relativity is a solution of $\kappa(R,T)$ gravity on any branch where
$\rho\mapsto(\varepsilon,\pi)$ is invertible.
\end{proposition}
\begin{proof}
We use $G_{\mu\nu}-\Lambda g_{\mu\nu}=\kappa(R,T)\,T_{\mu\nu}$ with signature $(+,-,-,-)$ and
$T_{\mu\nu}=(\rho+p)u_\mu u_\nu-p\,g_{\mu\nu}$. Since $\kappa$ is a scalar, it multiplies density and pressure alike,
\begin{equation}
 \kappa T_{\mu\nu}=\kappa_0\bigl[(\varepsilon+\pi)u_\mu u_\nu-\pi g_{\mu\nu}\bigr]\equiv\kappa_0T^{\rm eff}_{\mu\nu},
 \label{eq:Teff}
\end{equation}
so the field equations are Einstein's equations with the perfect fluid $(\varepsilon,\pi)$ and the same four-velocity. Their divergence
gives $\nabla^\mu T^{\rm eff}_{\mu\nu}=0$, which is the consistency condition $\nabla^\mu(\kappa T_{\mu\nu})=0$ of the theory; for matter
specified through the field equations no further equation is imposed, so the effective fluid obeys exactly the equations of general
relativity. The trace of the field equations gives $R=-\kappa T-4\Lambda=-\kappa_0(\varepsilon-3\pi)-4\Lambda$, so $R$ is a function of the effective variables (on a branch of $R(T)$, $1+\kappa_RT\neq0$). With $p=P(\rho)$ and $T=\rho-3P(\rho)$, the relations
$\varepsilon=\kappa(R,\rho-3P)\rho/\kappa_0$ and $\pi=\kappa(R,\rho-3P)P/\kappa_0$, with this $R$, define a curve in the
$(\varepsilon,\pi)$ plane parametrized by $\rho$. On any interval of $\rho$ on which $\rho\mapsto\varepsilon$ is invertible the curve is
the graph of a single-valued function $\pi=\Pi(\varepsilon)$, the effective equation of state; it differs from $P$ unless $\kappa$ is
constant or $P\propto\rho$. Conversely, let $(g,u,\varepsilon,\pi)$ solve general relativity with $\pi=\Pi(\varepsilon)$ and let
$\varepsilon$ take values in the image of such a branch. Define $\rho$ by inverting $\varepsilon(\rho)$ on that branch and $p=P(\rho)$.
Then $\kappa T_{\mu\nu}=\kappa_0T^{\rm eff}_{\mu\nu}$ pointwise by construction, so $G_{\mu\nu}-\Lambda g_{\mu\nu}=\kappa T_{\mu\nu}$, and
$\nabla^\mu(\kappa T_{\mu\nu})=\kappa_0\nabla^\mu T^{\rm eff}_{\mu\nu}=0$ by the Bianchi identity: the configuration solves
$\kappa(R,T)$ gravity. The correspondence $\rho\mapsto(\varepsilon,\pi)$ depends on $\kappa$ and $P$ non-linearly, and it is one-to-one
only branch by branch.
\end{proof}

\begin{corollary}[Constant $w$]
\label{cor:w}
If $p=w\rho$, then $\pi=w\varepsilon$. No measurement of the metric and the flow alone distinguishes the theory from general relativity with a $w$-fluid of density $\varepsilon$, within the image $\varepsilon\leq\max_\rho\kappa\rho/\kappa_0$.
\end{corollary}
\begin{proof}
$\pi=\kappa p/\kappa_0=w\,\kappa\rho/\kappa_0=w\varepsilon$ at every point, whatever the value of $\kappa$; by
Proposition~\ref{prop:degeneracy} the geometry and the flow are those of general relativity with this fluid.
\end{proof}

\begin{proposition}[Anisotropic matter]
A static anisotropic configuration is a static anisotropic configuration of general relativity with
$(\hat\kappa e,\hat\kappa p_r,\hat\kappa p_t)$, and $p_t/p_r$ is unchanged.
\end{proposition}
\begin{proof}
With $\hat\kappa=\kappa/\kappa_0$ and $T^\mu{}_\nu=\mathrm{diag}(e,-p_r,-p_t,-p_t)$ in the static frame,
$\kappa T^\mu{}_\nu=\kappa_0\,\mathrm{diag}(\hat\kappa e,-\hat\kappa p_r,-\hat\kappa p_t,-\hat\kappa p_t)$; the argument of
Proposition~\ref{prop:degeneracy} applies to this anisotropic fluid, and both pressures are multiplied by the same factor.
\end{proof}

\paragraph{Remarks.}
\begin{itemize}
\item The trace fixes $R$ algebraically, so the $R$-dependence reduces branch by branch to an effective $\kappa_{\rm eff}(T)$; branch
points $1+\kappa_RT=0$ are a separate class of singular surfaces. The trace equation $R+4\Lambda+\kappa(R,T)T=0$ determines $R(T)$
by the implicit function theorem wherever $1+\kappa_RT\neq0$, with $dR/dT=-(\kappa+T\kappa_T)/(1+\kappa_RT)$. Where the denominator
vanishes (signature $(+,-,-,-)$, $G_{\mu\nu}-\Lambda g_{\mu\nu}=\kappa T_{\mu\nu}$), $d\kappa_{\rm eff}/dT$ diverges and, generically, two
branches of $R(T)$ merge: the same matter admits two geometries, the converse of a material fold, while the effective equation of state
stays finite. If $\kappa$ is linear in $R$, $R$ diverges instead. The susceptibility of Eq.~\eqref{eq:susceptibility} unifies the two
kinds of singular surface. Including the response of the curvature, $\delta R=-\delta(\kappa T)$ from the trace, the nine traceless
directions still respond with $\kappa$, and the trace direction with
\begin{equation}
 \frac{\kappa+T\kappa_T}{1+\kappa_RT}=\frac{d(\kappa_{\rm eff}T)}{dT}:
 \label{eq:full-susceptibility}
\end{equation}
its zeros are the constitutive degeneracies, where the medium saturates, and its poles the branch points. The branch points are absent for
$\kappa(T)$, and therefore from the bounds of this work.
\item $\kappa(R,T)$ belongs to the class of theories coupled algebraically to $T_{\mu\nu}$, such as Eddington-inspired Born--Infeld
gravity, which are degenerate with a modification of the equation of state of matter \cite{DelsateSteinhoff2012,PaniSotiriouVernieri2013}.
\item In the medium form, Eq.~\eqref{eq:medium}, the degeneracy is the statement that the geometry sees only the total source.
\end{itemize}

\subsection{In what sense the theory is general relativity}
\label{sec:sense}

The degeneracy theorem invites the conclusion drawn for Rastall's theory, that $\kappa(R,T)$ is general relativity with relabelled
matter \cite{Visser2018}. The conclusion holds only in a restricted sense, and the restriction is where the theory has content. Three
statements have to be separated.

\emph{(i) A trivial global statement.} Every solution is a solution of general relativity with source
$T^{\rm eff}_{\mu\nu}=(\kappa/\kappa_0)T_{\mu\nu}$, which is conserved by the Bianchi identity. This holds for any modification of the
right-hand side and says nothing by itself; the content lies in whether $T^{\rm eff}$ is acceptable matter, and whether the
correspondence is one-to-one.

\emph{(ii) A local, branch-wise equivalence.} Call a \emph{branch} a maximal region of matter space on which
$T_{\mu\nu}\mapsto T^{\rm eff}_{\mu\nu}$ is invertible. On a branch, $T^{\rm eff}$ is a fluid with a single-valued effective equation
of state, and the converse of Proposition~\ref{prop:degeneracy} holds. Here, and only here, the theory is as degenerate as Rastall's,
and Visser's argument applies. A spacetime region whose matter stays on one branch is locally a solution of general relativity with an
ordinary fluid.

\emph{(iii) No global equivalence.} The map is non-linear and state-dependent, and it fails in three ways that no relabelling absorbs.
\begin{enumerate}
\item \emph{Saturation: the image is bounded.} In the linear model the effective density of dust cannot exceed $\rho_f/2$, and that of
vacuum energy cannot exceed $\rho_f/8$ (Fig.~\ref{fig:fold} and Sec.~\ref{sec:saturation}). Solutions of general relativity with larger
effective densities have no physical preimage. The theory therefore \emph{excludes} solutions of general relativity, and the exclusion
is what the bounds of Sec.~\ref{sec:saturation} test.
\item \emph{Folds: the map is not injective.} Two branches map onto the same effective fluid. If the normalized trace anomaly varies at
the fold ($d\Delta/d\ln e\neq0$), a configuration that crosses it has a general-relativistic counterpart whose effective equation of
state is not a single function, and the effective sound speed $d\pi/d\varepsilon$ diverges there (Proposition~\ref{prop:trace}). For
constant $w$ the effective equation of state $\pi=w\varepsilon$ is the same on both branches and the fold is geometrically invisible;
its content is then the saturation of $\varepsilon$.
\item \emph{Critical surfaces: total screening.} On $\kappa=0$ the effective source vanishes while the physical matter is regular, and
across it the effective source changes sign \cite{Teruel2026critical}. In general-relativistic language the repulsive region is sourced
by matter violating the energy conditions, although the physical matter is ordinary. The undivided Bianchi identity
$\nabla^\mu(\kappa T_{\mu\nu})=0$ imposes on such a surface the compatibility condition $T_{\mu\nu}\nabla^\mu\kappa=0$
\cite{Teruel2026critical}. In a static configuration it reads $p_r\,\partial_r\kappa=0$: a critical surface with $\partial_r\kappa\neq0$
can lie only where the radial pressure vanishes. For an isotropic perfect fluid this is the stellar surface, so critical surfaces are
not realized inside isotropic stars; a self-bound star with surface density $e_s=2\rho_f$ has a screened boundary, which is not a regular critical surface \cite{Teruel2026critical}; anisotropic matter with $p_r=0$ on an interior surface can host them. For matter obeying the dominant energy condition, and a nonvanishing vacuum coupling $\kappa(-4\Lambda,0)$ (as in the linear model), no regular critical surface is spacelike \cite{Teruel2026critical}. In any case a fold precedes them
(Proposition~\ref{prop:fold}).
\end{enumerate}
To these one adds the branch points $1+\kappa_RT=0$ of the $R$-dependence.

\paragraph{Contrast with Rastall.}
In Rastall's theory the map $T_{\mu\nu}\mapsto T_{\mu\nu}-cTg_{\mu\nu}$ is linear, has constant coefficients and is invertible for every
admissible parameter. Its image is all of general-relativistic matter, the theory has a single branch, and the equivalence is global;
what remains is the question of which tensor is the physical matter \cite{DarabiEtAl2018}. In $\kappa(R,T)$ neither set of solutions
contains the other: general relativity has solutions the theory excludes (saturation), and the theory has solutions that change branch
or cross critical surfaces, whose general-relativistic counterparts are not sourced by any single ordinary fluid.

\paragraph{Consequence for phenomenology.}
A configuration that lies within one regular branch is geometrically indistinguishable from general relativity; this is the case for
every construction that reports how a regular solution depends on the coupling. The testable content lies at the boundaries of the
branches, in the matter sector, and in matter known independently of gravity. These are the three channels of
Sec.~\ref{sec:channels}.

\paragraph{At which scale is $T$ evaluated?}
The coupling is a function of the stress tensor of a fluid description, that is, of $T_{\mu\nu}$ averaged over some scale $L$, which
the field equations do not fix. Free fall does not bound $L$: since $\kappa T_{\mu\nu}$ is exactly conserved and couples universally
to the metric, a small body follows a geodesic whatever its composition. If $L$ were nuclear, however, $\kappa$ would vary at fermi
scales inside every atom, between nuclei ($T_{\rm nuc}\simeq2.6\times10^{14}\,\mathrm{g\,cm^{-3}}$, $1-\kappa/\kappa_0\lesssim0.16$
at the allowed $\rho_f$) and the electron cloud ($\kappa\simeq\kappa_0$). The non-gravitational forces would then act through
$\nabla^\mu(\kappa T^{\rm m}_{\mu\nu})=\kappa F_{\nu\mu}J^\mu-T^{\rm EM}_{\mu\nu}\nabla^\mu\kappa$ (with $\nabla^\mu T^{\rm EM}_{\mu\nu}=-F_{\nu\mu}J^\mu$), with gradient terms at every nuclear
surface, and laboratory nuclear physics would no longer measure the physical equation of state. Whether this is excluded by precision
metrology of masses requires a microscopic treatment that we do not attempt. We adopt the macroscopic reading, with $L$ much larger
than nuclear and atomic dimensions, in the same way that the constitutive relations of electrodynamics in media hold between averaged
fields. It agrees with the medium reading \cite{Teruel2026Chen} and with the view of Delsate and Steinhoff that theories coupled
algebraically to $T_{\mu\nu}$ are distinguishable only through the microphysics of matter \cite{DelsateSteinhoff2012}. Channels 2 and 3 assume it:
they apply to matter that is a fluid on scales $\gg L$, such as neutron-star matter and the early-universe plasma, while nuclear matter
in the laboratory provides the physical equation of state.

\section{Three channels}
\label{sec:channels}

\begin{enumerate}
\item \emph{Exchange.} Matter with dynamics of its own, or observables of the physical number or temperature, compare $\rho$ with
$\varepsilon=\kappa\rho$. If the matter equations imply $\nabla T=0$, consistency requires $T_{\mu\nu}\nabla^\mu\kappa=0$, so a
non-constant $\kappa$ forces energy exchange. In mixtures the field equations leave $N-1$ free functions, and a closure is constitutive
input.
\item \emph{Non-invertibility.} Folds $\partial\varepsilon/\partial\rho=0$, saturation of the total source, and critical surfaces
$\kappa=0$. Beyond saturation, and across critical surfaces, no general-relativistic configuration with ordinary physical matter
corresponds; folds add content when the trace anomaly varies across them.
\item \emph{Independently known equation of state.} With non-constant $w$, $\kappa$ deforms the effective equation of state. This is
degenerate with the uncertainty of the equation of state unless the latter is fixed independently of gravity.
\end{enumerate}

\section{Channel 1: cosmological exchange}
\label{sec:exchange}

In a mixture the Bianchi identity fixes the total energy exchanged with the medium, $\sum_iQ_i=-\rho_{\rm tot}\,d\ln\kappa/dt$ with
$Q_i=\dot\rho_i+3H(\rho_i+p_i)$, but not two further things: how the exchange is shared among the components, and whether the energy
received changes the number of particles or heats them. We call the specification of both a \emph{closure}. It is constitutive input,
not a consequence of the field equations, and the cosmological bounds are bounds on pairs (coupling, closure). Throughout,
$\kappa\propto T_{\rm tot}^n$ locally, and the bounds constrain the slope $n$ at cosmological densities. In the linear model
$|n|\simeq T/2\rho_f$ is negligible at these densities, so channel 1 constrains the framework, not the linear model.

\paragraph{Closure A (separate effective conservation).}
$\rho_r\propto a^{-4}/\kappa(\rho_m)$; the temperature--redshift relation is
\begin{gather}
 \frac{T_\gamma(z)}{T_{\gamma,0}(1+z)}=\Bigl[\frac{\kappa(0)}{\kappa(z)}\Bigr]^{1/4},\\
 \beta=\frac{3n}{4(1+n)}\quad(\kappa\propto T^n),
\end{gather}
with the combined value $\beta=(7.6\pm8.0)\times10^{-3}$ ($1\sigma$) \cite{Luzzi2015,Avgoustidis2016} giving $-0.011<n<0.032$ ($2\sigma$). With photon-number conservation,
spectral distortions $\mu=5.05\,s$, $y=1.00\,s$, $s=3n/(1+n)$ (visibility functions of Ref.~\cite{ChlubaSunyaev2012}), and FIRAS \cite{Fixsen1996} give
\begin{equation}
 |n|\lesssim6\times10^{-6}\ (\mu),\qquad |n|\lesssim5\times10^{-6}\ (y),
\end{equation}
at $\rho_m\sim10^{-21}$--$10^{-11}\,\mathrm{g\,cm^{-3}}$.

\paragraph{Closure B (free radiation),}
favoured by the constitutive reading: radiation has no trace, so its perturbations lie in the traceless directions of the
susceptibility~\eqref{eq:susceptibility}, which respond with $\kappa$ and leave $T$ unchanged; radiation does not change $\kappa$ and is
conserved, $\rho_r\propto a^{-4}$. In vacuum and in a pure radiation era $T=0$, so $\kappa=\kappa_0$ and the background is that of
general relativity; traceless perturbations, among them those of radiation itself, respond with $\kappa_0$, while perturbations carrying
trace still respond with $\mathcal K=\kappa_0\delta^\alpha_{(\mu}\delta^\beta_{\nu)}+\kappa_T T_{\mu\nu}g^{\alpha\beta}$. Tensor modes propagate as in general relativity with the effective
fluid on any background, since $\delta R=\delta T=0$ for them. The
Bianchi identity then fixes the total injection into the species that carry trace, $\sum_iQ_i=-\rho_{\rm tot}\,d\ln\kappa/dt$, but not
how it is shared among them. Before recombination these species are baryons, cold dark matter and, until $T_\gamma\simeq30$~keV, the residual
$e^\pm$ pairs, which dominate the trace at nucleosynthesis ($T_{e^\pm}/\rho_m\simeq1.9\times10^3$ at 70~keV). To first order in $n$,
three sharing rules give:
\begin{itemize}
\item \emph{(T) shares proportional to each species' trace}, the natural rule in the medium reading. Every dust component changes its
comoving density by $d\ln(\rho_ia^3)=-n\,(\rho_{\rm tot}/T_{\rm tot})\,d\ln T_{\rm tot}$, so the baryon fraction of matter is preserved
and $\eta$ changes by
\begin{equation}
 \Delta\ln\eta=-n\int\frac{\rho_{\rm tot}}{T_{\rm tot}}\,d\ln T_{\rm tot}=1.6\times10^5\,n
\end{equation}
between 70~keV and recombination. The energy given to the pairs heats the plasma by a fraction $\sim15\,n$, negligible.
\item \emph{(M) only baryons and dark matter absorb.} The pairs still drive $\kappa$, while the amplification is
$\rho_{\rm tot}/\rho_m$ throughout, and $\Delta\ln\eta=6.9\times10^5\,n$.
\item \emph{(C) only dark matter absorbs.} $\eta$ is unchanged, and only the evolution of $\omega_c$ constrains $n$
(Table~\ref{tab:closures}).
\end{itemize}
We require $|\Delta\ln\eta|<0.03$ between nucleosynthesis and the CMB, a conservative tolerance given the agreement of $\omega_b$ from
Planck and from deuterium at the level of a few per cent \cite{Planck2018,Pitrou2021}. Rule (T) gives $|n|\lesssim1.9\times10^{-7}$,
stable for starting points between 70 and 40~keV and $2.5\times10^{-7}$ from 30~keV. Rule (M) is dominated by the earliest times, from
$4.3\times10^{-8}$ (70~keV) to $2.4\times10^{-7}$ (30~keV); until a nucleosynthesis network is run we quote $|n|\lesssim2\times10^{-7}$
for both. The pairs fall below 1\% of the trace at $T_\gamma\simeq24$~keV. Neglecting the pair contribution to the trace, as in a pure
matter--radiation model, gives $1.1\times10^{-7}$ and is not a valid approximation at nucleosynthesis.

\paragraph{Baryon-number conservation.}
Rules (T) and (M) treat matter as dust, so the energy received changes the number of baryons. The Bianchi identity forces this for a
single dust component, where only the dressed number is conserved, but in a mixture it is a choice, and it violates baryon-number
conservation. If the medium conserves particle numbers, the energy given to baryons and pairs becomes heat of the tightly coupled
photon--baryon plasma. With rule (T) this gives, to first order in $n$, a fractional heating $18.9\,n$ before $z\simeq2\times10^6$, where
it thermalizes and changes $\eta$ by $-14\,n$, and the distortions $\mu=4.1\,n$ and $y=1.4\,n$ afterwards. FIRAS gives
\begin{equation}
 |n|\lesssim2.2\times10^{-5}\ (\mu),\qquad |n|\lesssim1.1\times10^{-5}\ (y),
\end{equation}
comparable to closure A. The fate of the dark-matter share is irrelevant here.

\paragraph{Closure A$'$ (thermal photon creation).}
If the exchange creates thermal photons, the photon number grows with the injected energy, $|\Delta\ln\eta|=\tfrac34|n|\,\Delta\ln T_{\rm tot}\simeq34|n|$ between 70~keV and recombination (pairs included), and the tolerance $|\Delta\ln\eta|<0.03$ gives $|n|\lesssim9\times10^{-4}$. This closure is disfavoured by the
constitutive reading.

\paragraph{The ladder of closures.}
Since $n$ is a local slope, each row of Table~\ref{tab:closures} constrains it in the density window probed by its observable. For rule
(C), the comoving dark-matter density grows by $26\,n$ between recombination and today and by $120\,n$ from $z=10^5$ to recombination;
the agreement of $\omega_c$ from the CMB and from late-time probes at the 5\% level gives the estimate in the table, and a Boltzmann code
would sharpen it. A nucleosynthesis network with $\eta(t)$ would do the same for rules (T) and (M).

\begin{table*}[t]
\centering\small
\caption{Bounds on the local slope $n=d\ln\kappa/d\ln T$ for each closure, with the density window that dominates each observable.}
\label{tab:closures}
\setlength{\tabcolsep}{3pt}
\begin{tabular}{@{}llcc@{}}
\toprule
Closure & Observable & $T_{\rm tot}$ [g\,cm$^{-3}$] & $|n|\lesssim$\\
\midrule
B (T) or (M), created & $\eta$ & $10^{-5}$--$10^{-1}$ & $2\times10^{-7}$\\
B (T), $N_b$ conserved & $\mu$; $y$ & $10^{-16}$--$10^{-11}$; $10^{-21}$--$10^{-16}$ & $1\times10^{-5}$\\
A & $\mu$, $y$ & $10^{-21}$--$10^{-11}$ & $5\times10^{-6}$\\
A$'$ & $\eta$, $T_\gamma(z)$ & $10^{-21}$--$10^{-1}$ & $9\times10^{-4}$\\
B (C), dark matter & $\omega_c$, CMB vs.\ late & $10^{-30}$--$10^{-20}$ & $\sim2\times10^{-3}$\\
\bottomrule
\end{tabular}
\end{table*}

\paragraph{Consequence.}
Closures A and B, with the trace-proportional sharing and with or without particle creation, force the coupling to be flat at
cosmological densities, to $10^{-5}$ or better. The bound weakens roughly as $1/f_b$ when the baryon share $f_b$ of the exchange is
reduced below its trace fraction, and continuously approaches rule (C); closure A$'$ gives $10^{-3}$. Which closure holds is not decided
by the field equations but by the microscopic model of the medium (Sec.~\ref{sec:discussion}), which would turn this ladder into a
single prediction. Independently of the closure, late-time acceleration cannot come from $\kappa$: by Corollary~\ref{cor:w}, dust
remains effective dust. For bounds on nonminimally coupled theories from nucleosynthesis and the CMB see
Refs.~\cite{AvelinoAzevedo2018,AzevedoAvelino2018}.
\section{Channel 2: folds and saturation}
\label{sec:saturation}

\subsection{Fold criterion for realistic matter}

For $\kappa=\kappa_0(1-T/2\rho_f)$ and $p(e)$ with $c_s^2=dp/de$,
\begin{equation}
 \frac{d\varepsilon}{de}=1-\frac{\Phi}{2\rho_f},\qquad \Phi=2e-3p-3e\,c_s^2;
 \label{eq:Phi}
\end{equation}
a fold exists if and only if $\Phi$ crosses $2\rho_f$. Stiffness removes the fold, and, where $d\Delta/d\ln e\neq0$, effective causality ($c_{\rm eff}\leq1$, if $c_s^2>p/e$) or effective stability ($c_{\rm eff}^2\geq0$, if $c_s^2<p/e$) fails before it. For anisotropic matter with constitutive relations $p_r(e)$, $p_t(e)$ the same holds with
$T=e-p_r-2p_t$ and
\begin{gather}
 \Phi=\frac{d(eT)}{de}=T+e\frac{dT}{de},\\
 \frac{dT}{de}=1-c_r^2-2c_t^2,\qquad c_{r,t}^2=\frac{dp_{r,t}}{de},
\end{gather}
which reduces to $2e-3p-3ec_s^2$ in the isotropic case. The fold and the critical surface $\kappa=0$ are distinct loci: the first is
reached when $\Phi=2\rho_f$, the second when $T=2\rho_f$. For dust they sit at $\rho_f$ and $2\rho_f$ (Fig.~\ref{fig:fold}).

\begin{proposition}[The fold precedes the critical surface]
\label{prop:fold}
Let $\lambda>0$ and let matter, isotropic or anisotropic, be described by constitutive relations $p_r(e)$, $p_t(e)$ that are continuous and $C^1$ except at
finitely many points, and let $T(e)$ first reach $2\rho_f$ from below at $e_1$. Then the fold occurs at a density $e_f<e_1$. In the
isotropic case $\Phi-T=e(1-3c_s^2)$, and at $e_1$ one has $c_s^2\leq1/3$ and $\Phi\geq2\rho_f$.
\end{proposition}
\begin{proof}
The gravitating density $\varepsilon(e)=e\,(1-T/2\rho_f)$ is positive on $(0,e_1)$ and vanishes at $e=0$ and at $e=e_1$. By Rolle's
theorem it has a maximum at some $e_f\in(0,e_1)$, where $d\varepsilon/de=0$, i.e.\ $\Phi(e_f)=2\rho_f$. With a first-order transition
the maximum still exists, but $\Phi$ is not defined there. The fold is a property of the equation of state, not necessarily of a stable
star.
\end{proof}

The argument uses neither isotropy nor causality: it only uses that $\kappa=0$ maps matter at $e_1$ to the effective vacuum, the same
image as $e=0$, so the map from physical to effective matter cannot be injective on $[0,e_1]$. For anisotropy that depends on the
geometry, as in the Horvat model, it applies along any stellar profile on which $e$ is monotonic.

A second non-invertibility locus concerns matter whose stress eigenvalues vary independently (non-barotropic, or anisotropic with free
pressures); on a barotropic equation of state the relevant locus is $\Phi=2\rho_f$. The pointwise map $T_{\mu\nu}\mapsto\kappa(T)T_{\mu\nu}$
has Jacobian determinant proportional to $\kappa^{N-1}(\kappa+T\kappa_T)$, with $N$ the number of independent eigenvalues; this is the
constitutive degeneracy $\det\mathcal K=\kappa^9(\kappa+T\kappa_T)$ of Eq.~\eqref{eq:susceptibility} \cite{Teruel2026Chen}. In the linear model it vanishes at
$T=\rho_f$, which any continuous path in matter space crosses before $T=2\rho_f$. For $p=we$ the equation-of-state curve is a ray,
$\Phi=2T$, and the two loci coincide.

In the language of Ref.~\cite{Teruel2026critical}, the critical surfaces $\kappa=0$ are not realized inside isotropic perfect-fluid
stars. Proposition~\ref{prop:fold} adds that, for any matter, the map from physical to effective matter ceases to be invertible before
$\kappa=0$ is reached. The two statements are consistent: a fold may exist in the equation of state while the critical surface does
not. For $\lambda>0$ matter with $T<0$, such as the stiff gravastar shell ($T=-2\rho$), has $\kappa>\kappa_0$ and reaches neither locus.

\subsection{Neutron stars}
\label{sec:ns}

We use the piecewise-polytropic SLy, APR4 and MPA1 equations of state \cite{Read2009} and the anisotropy of Horvat et al.,
$p_t-p_r=\alpha\,p_r\,2m/r$ \cite{Horvat2011}; the fold and causality conditions are imposed along the profile of the
$2\,M_\odot$ star (Table~\ref{tab:ns}). For the isotropic equations of state the viability bound lies above the fold-existence
threshold, so in stable, causal $2\,M_\odot$ stars there is no fold anywhere in the equation of state up to the central density, and by
Proposition~\ref{prop:fold} no critical surface either. The fold is a property of the equation of state at $\rho_f$ below the bound, not
of viable stellar interiors. Anisotropy shifts the bound in both directions: $\alpha=-1$ raises the trace and the bound, up to
$4.6\times10^{14}\,\mathrm{g\,cm^{-3}}$; $\alpha=+1$ lowers both, below the isotropic fold threshold. Above the threshold,
mass--radius is that of general relativity with the deformed equation of state $\Pi(\varepsilon)$ (channel 3).

\begin{table}[t]
\centering\small
\caption{Neutron-star bounds on $\rho_f$ [$10^{14}\,\mathrm{g\,cm^{-3}}$].}
\label{tab:ns}
\begin{tabular}{@{}lccc@{}}
\toprule
 & SLy & APR4 & MPA1\\
\midrule
fold exists (isotropic) for $\rho_f<$ & 3.74 & 4.05 & 3.15\\
causal, stable $2.0\,M_\odot$ star: $\rho_f>$ & 3.94 & 4.18 & 3.31\\
\quad Horvat $\alpha=-1$ & 4.47 & 4.63 & 3.65\\
\quad Horvat $\alpha=+1$ & 3.65 & 3.96 & 3.09\\
\bottomrule
\end{tabular}
\end{table}

\subsection{The early-universe plasma}
\label{sec:plasma}

\begin{figure}[t]
\centering
\includegraphics{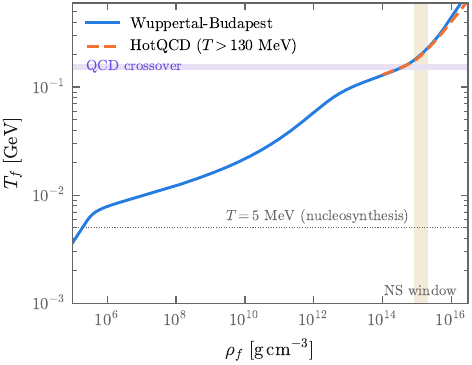}
\caption{Temperature of the plasma fold, $\Phi=d(eT)/de=2\rho_f$ with $T$ the trace of the plasma, as a function of $\rho_f$, with the
Wuppertal--Budapest trace anomaly and the HotQCD pressure (above $130$~MeV), photons and leptons. The isotropic two-solar-mass bound
$\rho_f\gtrsim3.3\times10^{14}$ corresponds to the QCD crossover; for $\rho_f$ in the neutron-star window, and if $\kappa$ is linear up
to the plasma fold, the plasma phase connected to today began below $\simeq0.23$~GeV.}
\label{fig:plasma}
\end{figure}

$\Phi=d(eT)/de$, with $T$ the trace of the plasma (the interaction measure of QCD plus mass thresholds). With the Wuppertal--Budapest
parametrization of the QCD interaction measure \cite{Borsanyi2014}, cross-checked with the HotQCD pressure \cite{HotQCD2014} above
130~MeV, and the photon and lepton content, the fold temperature is given in Table~\ref{tab:foldT} and Fig.~\ref{fig:plasma}.
\begin{table}[t]
\caption{Temperature of the plasma fold for several fold densities.}
\label{tab:foldT}
\centering\small
\begin{tabular}{@{}lc@{\hspace{2.5em}}lc@{}}
\toprule
$\rho_f$ [g\,cm$^{-3}$] & $T_f$ [GeV] & $\rho_f$ [g\,cm$^{-3}$] & $T_f$ [GeV]\\
\midrule
$10^8$ & 0.012 & $10^{15}$ & 0.185\\
$3.3\times10^{14}$ & 0.15 & $2\times10^{15}$ & 0.225\\
$4.7\times10^{14}$ & 0.16 & $10^{16}$ & 0.41--0.45\\
$8\times10^{14}$ & 0.175 & & \\
\bottomrule
\end{tabular}
\end{table}
The two parametrizations agree to $\sim5$~MeV below 0.4~GeV; above it they give the range quoted, and charm and the perturbative trace
anomaly, not included in the $2+1$-flavour fits, would lower it. The neutron-star bound corresponds to the QCD crossover. A plasma at
the electroweak scale needs $\rho_f\gtrsim5.6\times10^{25}\,\mathrm{g\,cm^{-3}}$, including top, $W$, $Z$ and Higgs thresholds with their
zero-temperature masses.

\paragraph{A maximum temperature and its correlations.}
The electroweak and inflationary rows of Table~\ref{tab:bounds} are bounds only if the universe reached those scales, which is not
observed: the hottest epoch observed directly is nucleosynthesis. Without that assumption the plasma fold limits the thermal history.
Towards the past $\varepsilon$ grows, and at the fold $d\varepsilon/de=0$, so $de/dt$ diverges while $H$ and $\dot H$ stay finite: the
geometry is regular, but the plasma evolution ends, and the second branch, which heats on expansion, does not connect to the present
universe. The plasma phase connected to today therefore began at a temperature no higher than $T_f$ (in practice slightly below it,
where $c_{\rm eff}$ reaches 1), and something else preceded it. This requires two assumptions: that $\kappa(T)$ is linear up to
$T\simeq\rho_f$, a factor 1--3.5 beyond the traces probed by neutron-star cores ($T\lesssim7\times10^{14}\,\mathrm{g\,cm^{-3}}$), since
the trace at the plasma fold is $(0.9$--$1.2)\rho_f$; and that the plasma dominates the trace, since a component with negative trace,
such as kination ($T=-2e$), raises $\kappa$ above $\kappa_0$ and removes the fold even when subdominant. For $\rho_f$ in the neutron-star
window $(0.8$--$2)\times10^{15}\,\mathrm{g\,cm^{-3}}$ of Sec.~\ref{sec:eos} this gives:
\begin{itemize}
\item $T_{\max}\simeq0.17$--$0.23$~GeV for the plasma phase, above nucleosynthesis and neutrino decoupling, which are unchanged;
\item if the preceding stage is matter-driven inflation, its effective density obeys $\varepsilon_V\leq\rho_f/8$, i.e.\
$\varepsilon_V^{1/4}\lesssim0.14$--$0.18$~GeV, with inflationary tensor modes at $r\sim10^{-69}$; the reheated radiation obeys the same
cap, so $T_{\rm rh}\lesssim0.09$--$0.12$~GeV, above the nucleosynthesis bound $T_{\rm rh}\gtrsim4$--$5$~MeV \cite{Hannestad2004,deSalas2015} and below the QCD crossover, and the universe was never in the quark--gluon plasma phase;
\item no first-order phase transition above $T_{\max}$, and no gravitational-wave background from one; transitions below it, relevant
for the nanohertz band, remain possible;
\item dark matter cannot be produced by standard thermal freeze-out above $T_{\max}$, which requires $m\lesssim x_fT_{\max}\sim3$--$6$~GeV
(and $\lesssim2$--$3$~GeV after matter-driven inflation); since $s$-wave annihilation to visible channels below 10--30~GeV is already
excluded by the CMB \cite{Planck2018,Slatyer2016}, the standard thermal WIMP is excluded, while non-thermal production in low-reheating cosmologies remains;
\item sphalerons are never in equilibrium, which excludes electroweak baryogenesis and all forms of leptogenesis; Affleck--Dine
baryogenesis \cite{AffleckDine1985} and mesogenesis at 10--100~MeV \cite{ElorEscuderoNelson2019} survive; the post-inflationary axion scenario is excluded and misalignment is modified.
\end{itemize}
Conversely, under the same assumption of linearity, a detection of inflationary $B$-modes with $r\simeq10^{-3}$ requires
$\varepsilon_V^{1/4}\simeq6\times10^{15}$~GeV and hence $\rho_f\gtrsim2\times10^{81}\,\mathrm{g\,cm^{-3}}$, at which neutron stars are
general-relativistic to any foreseeable precision. Neutron-star structure, the thermal history and inflationary tensor modes, unrelated
in general relativity, are thus tied by one parameter. The correlation can be evaded by a coupling that departs from linearity between
the traces probed by neutron stars and those at the plasma fold; by a component with negative trace; by geometric inflation, which is
not capped but must still reheat below $T_{\max}$; by a non-inflationary origin of perturbations, such as a curvaton; or by dark sectors
with a small trace. Its weak point is the horizon problem: within matter-driven inflation it requires inflation at
$\varepsilon_V^{1/4}\lesssim0.2$~GeV, with an extremely flat potential ($\epsilon_H\sim10^{-71}$, about 18 e-folds, 22 for the scale $a_0H_0$ with instantaneous reheating at $T_{\rm rh}\simeq0.1$~GeV) to produce the
observed amplitude of perturbations. If no such stage is viable, the neutron-star window is in tension with the origin of cosmological
perturbations.
\subsection{Saturation of the vacuum}
\label{sec:vacuum}

\begin{figure*}[t]
\centering
\includegraphics{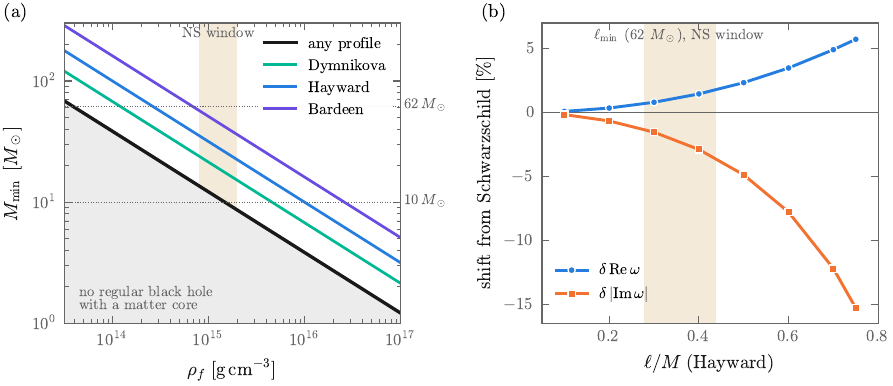}
\caption{Regular black holes with matter cores. (a) Minimum mass for a de Sitter core capped at $\rho_f/8$: the profile-independent bound
$M_*=21\,M_\odot(\rho_f/3.3\times10^{14}\,\mathrm{g\,cm^{-3}})^{-1/2}$ and the Dymnikova, Hayward and Bardeen profiles ($1.76$, $2.60$ and
$4.19\,M_*$); the shaded region admits no regular black hole with a matter core. (b) Shift of the fundamental axial $l=2$ quasinormal
mode of the Hayward metric relative to Schwarzschild ($\omega M=0.3737-0.0890i$), from time-domain integration. The band is the minimum
core size of a $62\,M_\odot$ remnant for $\rho_f$ in the neutron-star window.}
\label{fig:bh}
\end{figure*}

For vacuum-like matter, $p=-\rho$, the trace is $T=4\rho$ and the linear coupling is $\kappa=\kappa_0(1-2\rho/\rho_f)$, so that the
gravitating density is
\begin{equation}
 \varepsilon=\rho\Bigl(1-\frac{2\rho}{\rho_f}\Bigr).
\end{equation}
It grows with $\rho$ up to the fold at $\rho=\rho_f/4$, where it reaches
\begin{equation}
 \varepsilon_{\rm vac}\leq\frac{\rho_f}{8},
 \label{eq:vacuum-cap}
\end{equation}
decreases beyond it, and vanishes on the critical surface $\rho=\rho_f/2$ (Fig.~\ref{fig:fold}a). However large the physical density of
a vacuum-like region of matter, its geometry is that of a de Sitter region of effective density at most $\rho_f/8$: in the medium
reading, the medium saturates. More generally, for matter with $T=q\rho$ the same computation gives $\varepsilon\leq\rho_f/(2q)$,
the cap $\rho_f/2$ of dust for $q=1$ and $\rho_f/8$ for $q=4$. The bound is pointwise: it holds at any point where the stress tensor
is of de Sitter type ($q=4$), whatever the profile around it, and it is attained only at the fold, where the two physical branches
meet. Scope: the linear model with $\lambda>0$ and vacuum energy carried by matter, not a geometric $\Lambda$; for a general $\kappa(R,T)$
a cap exists only if $\kappa_{\rm eff}(x)\,x$ is bounded.
\begin{itemize}
\item \emph{Inflation:} $\rho_f\geq8\varepsilon_V$; $\varepsilon_V^{1/4}=1.4\times10^{16}$~GeV ($r\simeq0.036$ \cite{BICEPKeck2021}) gives
$\rho_f\gtrsim7\times10^{82}\,\mathrm{g\,cm^{-3}}$, and $r=10^{-3}$ gives $2\times10^{81}$.
\item \emph{Gravastars.} The de Sitter interior of radius $R_1$ carries at most $\frac{4\pi}{3}\frac{\rho_f}{8}R_1^3$. The stiff shell
($p=\rho$, $q=-2$) is not bounded for $\lambda>0$. With shell fraction $f=M_{\rm sh}/M$ and compactness $C=2GM/c^2R$,
$M\geq M_*\sqrt{1-f}\,C^{3/2}$, where $M_*\simeq21\,M_\odot(\rho_f/3.3\times10^{14}\,\mathrm{g\,cm^{-3}})^{-1/2}$. Compact gravastars lighter than $M_*$ must
therefore be shell-dominated. In the gravastars of Ref.~\cite{TeruelEtAl2024gravastar} the interior obeys $p=-\rho$ with $\kappa\rho$ constant, for each of the
four couplings considered there; by Corollary~\ref{cor:w} it is the de Sitter interior of a gravastar of general relativity with
effective density $\kappa\rho/\kappa_0$, whose only content in the linear model is the cap $\kappa\rho/\kappa_0\leq\rho_f/8$. The shell is
degenerate as well: for $p=\rho$ the effective fluid is stiff, and in the thin-shell approximation its metric and the junction stresses
do not depend on $\kappa$. Its effective density $b'/r^2=-D_{\rm sh}/r^4$ is negative, so a shell of positive physical density requires
$\kappa<0$: the dependence on the coupling found there reduces to whether the shell lies in the repulsive sector
\cite{Teruel2026critical}. In the linear model $\kappa>\kappa_0$ on the shell, which is why no shell of positive density compatible with
the thin-shell approximation was found; the shells of positive density obtained for the other couplings have $\kappa<0$, opposite to the
interior.
\item \emph{Regular black holes.} Consider a horizon at $r_h$ and a matter density that is monotonically decreasing from a de Sitter
centre. Then $m(r_h)\leq\frac{4\pi}{3}\varepsilon_0r_h^3$ and $r_h=2Gm(r_h)/c^2\leq2GM/c^2$, so
\begin{equation}
 \varepsilon_0\geq\frac{3c^6}{32\pi G^3M^2}
\end{equation}
for any profile and any horizon, since $m(r)$ is non-decreasing for $\varepsilon\geq0$. Combined with $\varepsilon_0\leq\rho_f/8$, this
gives $M\geq M_*\simeq21\,M_\odot(\rho_f/3.3\times10^{14}\,\mathrm{g\,cm^{-3}})^{-1/2}$ (Fig.~\ref{fig:bh}a). In the class $g_{tt}g_{rr}=-1$ ($p_r=-\varepsilon$,
which includes Hayward \cite{Hayward2006}, Bardeen \cite{Bardeen1968} and Dymnikova \cite{Dymnikova1992}), $q=4+r\varepsilon'/\varepsilon$ equals 4 at every maximum of $\varepsilon$, so
$\varepsilon_{\max}\leq\rho_f/8$ holds without monotonicity, also for cores that are not de Sitter. Specific profiles are stricter: the
minimum mass with a horizon is $1.76M_*$ (Dymnikova), $\frac{3\sqrt3}{2}M_*=2.60M_*$ (Hayward) and $\sqrt{81\sqrt3/8}\,M_*=4.19M_*$
(Bardeen). Profile-independently, a regular black hole of $10\,(5)\,M_\odot$ with a matter core requires
$\rho_f\geq1.5\times10^{15}\,(5.9\times10^{15})\,\mathrm{g\,cm^{-3}}$. The bound is algebraic in the eigenvalues of $T_{\mu\nu}$ and
holds inside the horizon. The cap is equivalently a minimum core size: for Hayward, $\varepsilon_0=3c^2/(8\pi G\ell^2)\leq\rho_f/8$ gives
$\ell\geq c\sqrt{3/(\pi G\rho_f)}\simeq36\,\mathrm{km}\,(\rho_f/10^{15})^{-1/2}$, independent of the mass, so near the minimum mass the
core is comparable to the horizon. This correlates two sectors: if $\rho_f$ lies in the range $(0.8$--$2)\times10^{15}\,\mathrm{g\,cm^{-3}}$
in which the neutron-star deviations of Sec.~\ref{sec:eos} are visible, regular black holes with matter cores require
$M\gtrsim8.6$--$13.6\,M_\odot$ for any profile, and 15--24 (Dymnikova), 22--35 (Hayward) and 36--57$\,M_\odot$ (Bardeen). Conversely, a
regular black hole of $10\,M_\odot$ with a matter core requires $\rho_f\geq1.5\times10^{15}$ for any profile and
$\gtrsim10^{16}\,\mathrm{g\,cm^{-3}}$ for Hayward, where the neutron-star shifts are small (at $2\times10^{15}$, $\Lambda_{1.4}$ of SLy
is 450 against 296 in general relativity) or negligible. It does not apply to a geometric regularization, to $\lambda<0$, or to regions in the sector $\kappa<0$. Outside the class $p_r=-\varepsilon$, shells with $q\leq0$ are not bounded, and monotonicity is needed.
\end{itemize}

\paragraph{Ringdown.}
For Hayward cores the minimum core size implies a minimum deviation of the ringdown; profile-independently the minimum deviation is
zero, since for $M>M_*$ a core at the density cap can lie entirely inside the horizon, with an exterior arbitrarily close to
Schwarzschild. Axial perturbations change neither $T$ nor $R$ at
linear order, so $\kappa$ is unperturbed, and they obey the equations of general relativity with the effective fluid; with vanishing
anisotropy perturbations ($\delta T^\mu{}_\nu=0$, the model of Ref.~\cite{Bolokhov2025}; for sources in nonlinear electrodynamics the
axial sector couples to electromagnetic perturbations) the master potential is the standard one for Hayward,
$V=f\,[l(l+1)/r^2-6m/r^3+2m'/r^2]$ \cite{Bolokhov2025}. A time-domain integration gives for the fundamental $l=2$ mode, relative to
Schwarzschild ($\omega M=0.3737-0.0890\,i$ \cite{Leaver1985}, reproduced to $10^{-4}$), the shifts of Table~\ref{tab:ringdown},
\begin{table}[t]
\caption{Shift of the fundamental $l=2$ axial mode of the Hayward metric relative to Schwarzschild, from time-domain integration.}
\label{tab:ringdown}
\centering\footnotesize
\setlength{\tabcolsep}{4pt}
\begin{tabular}{@{}lccccc@{}}
\toprule
$\ell/M$ & 0.3 & 0.4 & 0.5 & 0.6 & 0.7\\
\midrule
$\delta\,\mathrm{Re}\,\omega$ & $+0.8\%$ & $+1.5\%$ & $+2.3\%$ & $+3.5\%$ & $+4.9\%$\\
$\delta\,|\mathrm{Im}\,\omega|$ & $-1.5\%$ & $-2.9\%$ & $-4.9\%$ & $-7.8\%$ & $-12\%$\\
\bottomrule
\end{tabular}
\end{table}
in agreement with the WKB values of Ref.~\cite{Bolokhov2025} (Fig.~\ref{fig:bh}b). Since
$\ell_{\min}/M\simeq24\,(\rho_f/10^{15})^{-1/2}/(M/M_\odot)$, a remnant of $62\,M_\odot$ \cite{LVK2025area} with a Hayward matter core must deviate by at
least $+1.8\%$ ($+1.4\%$, $+0.7\%$) in frequency and $-3.6\%$ ($-2.8\%$, $-1.3\%$) in damping rate for $\rho_f=8\times10^{14}$
($10^{15}$, $2\times10^{15}$)~g\,cm$^{-3}$. GW250114 gives $\delta\hat f_{220}=0.02^{+0.02}_{-0.02}$ and
$\delta\hat\tau_{220}=-0.01^{+0.10}_{-0.09}$ (90\%) \cite{Abac2026}: the predicted shifts are compatible with the data, and the
damping-time shift is about three times smaller than its error. Since the remnant rotates ($\chi\simeq0.68$) and the estimate is
static, the comparison is one of orders of magnitude; third-generation detectors would reach the predicted level. The test applies to
the joint hypothesis of matter-core regular black holes and $\rho_f$ in the neutron-star window. The estimate neglects rotation and the
polar sector, which perturbs $T$ and is modified by $\kappa$; both are left for future work.

\subsection{Hierarchy of bounds on \texorpdfstring{$\rho_f$}{rho\_f}}
\label{sec:hierarchy}

Table~\ref{tab:bounds} and Fig.~\ref{fig:bounds} collect the bounds. The electroweak and inflationary rows are conditional on the
universe having reached those scales; without that assumption the plasma fold sets a maximum temperature (Sec.~\ref{sec:plasma}). A
conditional bound, separate from the observational ones: if regular black holes of $10\,(5)\,M_\odot$ with matter cores exist,
$\rho_f\geq1.5\times10^{15}\,(5.9\times10^{15})\,\mathrm{g\,cm^{-3}}$.

\begin{table}[t]
\centering\small
\caption{Lower bounds on the fold density $\rho_f$ of the linear model.}
\label{tab:bounds}
\setlength{\tabcolsep}{3pt}
\begin{tabular}{@{}p{0.27\columnwidth}lp{0.38\columnwidth}@{}}
\toprule
Bound & $\rho_f$ [g\,cm$^{-3}$] & Assumption\\
\midrule
Nucleosynthesis & $\gtrsim2\times10^5$ & fold after $T_\gamma\simeq5$~MeV\\
Neutron stars & $\gtrsim3.1\times10^{14}$ & $2\,M_\odot$; $(3.3$--$4.2)\times10^{14}$ isotropic, $(3.1$--$4.6)\times10^{14}$ anisotropic\\
Radii, $R_{1.4}\lesssim13.5$~km & $\gtrsim6.6\times10^{14}$ & HLPS soft; WFF1 $6.6\times10^{14}$ (below the chiral band)\\
Tidal, $\Lambda_{1.4}\leq580$ & $\gtrsim8\times10^{14}$ & EoS tested; $8.3\times10^{14}$ with $c_s^2(2n_0)\geq0.10$\\
Electroweak era & $\gtrsim5.6\times10^{25}$ & if the universe reached $\sim150$~GeV\\
Inflation & $\gtrsim2\times10^{81}$ & if $r\gtrsim10^{-3}$ (matter-driven)\\
\bottomrule
\end{tabular}
\end{table}

\section{Channel 3: the equation of state and the trace anomaly}
\label{sec:eos}

Above the fold threshold, a star in $\kappa(T)$ is a star of general relativity with the deformed equation of state $\Pi(\varepsilon)$.
The deformation has a simple structure when it is written in terms of the normalized trace anomaly
\begin{equation}
 \Delta\equiv\frac13-\frac pe=\frac{T}{3e},
\end{equation}
the quantity used to characterize the approach of dense matter to conformality \cite{Fujimoto2022}.

\subsection{The trace anomaly is invariant}

\begin{proposition}[Trace-anomaly invariance]
\label{prop:trace}
For any coupling $\kappa(T)$, and branch by branch for $\kappa(R,T)$, the effective fluid has the same normalized trace anomaly as the
physical one at the corresponding density,
\begin{equation}
 \Delta_{\rm eff}(\varepsilon)\equiv\frac13-\frac\pi\varepsilon=\Delta(e),\qquad \varepsilon=\frac{\kappa(T)}{\kappa_0}\,e.
\end{equation}
Its sound speed is
\begin{gather}
 c_{\rm eff}^2=\frac{d\pi}{d\varepsilon}=\frac13-\Delta-\frac1D\frac{d\Delta}{d\ln e},\\
 D\equiv\frac{d\ln\varepsilon}{d\ln e}=1+\frac{e\kappa_T}{\kappa}\frac{dT}{de},
\end{gather}
with $D=(1-\Phi/2\rho_f)/(1-T/2\rho_f)$ in the linear model.
\end{proposition}
\begin{proof}
$\pi/\varepsilon=p/e$ because both are multiplied by $\kappa/\kappa_0$. The physical sound speed decomposes as
$c_s^2=(\frac13-\Delta)-d\Delta/d\ln e$ \cite{Fujimoto2022}; the effective one is the same expression with $\ln e$ replaced by
$\ln\varepsilon$, and $d\ln\varepsilon=D\,d\ln e$.
\end{proof}

The theory therefore acts on the equation of state only through the relabelling of densities $e\mapsto\varepsilon$. Three consequences
follow.
\begin{enumerate}
\item \emph{Conformal points are fixed points.} Where $\Delta=0$ one has $T=0$, $\kappa=\kappa_0$ and $\varepsilon=e$. The density at
which the trace anomaly changes sign is the same in $\kappa(T)$ gravity and in general relativity. This holds only at the zeros:
asymptotically $T=3e\Delta$ grows with $e$ (in perturbative QCD $e-3p\propto\alpha_s\mu^4$), so $\kappa/\kappa_0$ does not tend to 1, and
in the linear model the perturbative regime is far from the identity map. The location of a zero inferred from neutron-star data, where
the median of $\Delta$ turns negative at $\varepsilon\approx700$~MeV\,fm$^{-3}$ in Ref.~\cite{Brandes2023}, carries over to the
physical matter; the posterior would change, because the chiral-EFT and causality priors act on the physical, not the effective,
equation of state. Constant $\Delta$, i.e.\ constant $w$, is the degenerate case of Corollary~\ref{cor:w}.
\item \emph{Only the non-conformal running is modified.} The term $\frac13-\Delta$ is untouched; the derivative term, which produces the
peak of $c_s^2$ inferred from observations \cite{Fujimoto2022}, is divided by $D$. For $\lambda>0$, $D<1$ where $c_s^2<\frac13$
(amplification), $D=1$ where $c_s^2=\frac13$, and $D>1$ where $c_s^2>\frac13$ (damping). At the fold $D=0$ and $c_{\rm eff}^2$ diverges
unless $d\Delta/d\ln e=0$ there.
\item \emph{The relabelling is largest where the trace is largest.} Since $dT/de=1-3c_s^2$, $T$ is maximal where $c_s^2=\frac13$. For the
equations of state below this happens at $e\simeq340$--$490$~MeV\,fm$^{-3}$ (260 for HLPS stiff), i.e.\ $(2.2$--$3.3)\,e_0$; where $\Delta<0$ the sign is
reversed and $\kappa>\kappa_0$.
\end{enumerate}

\paragraph{Departures at saturation density.}
Departures are not confined to supranuclear densities. At saturation, $\Delta\simeq0.32$ and $T(n_0)\simeq2.6\times10^{14}\,\mathrm{g\,cm^{-3}}$,
so the gravitating density of matter differs from its energy density by $1-\kappa/\kappa_0=T/2\rho_f\simeq0.20$ for
$\rho_f=6.5\times10^{14}$ and $0.13$ for $10^{15}\,\mathrm{g\,cm^{-3}}$. This is the density range in which chiral effective field theory
determines the equation of state independently of gravity \cite{Hebeler2013,Drischler2020}, and it is the origin of the large shifts
below.

\subsection{Radii and tidal deformabilities}
\label{sec:tidal}

\begin{figure}[t]
\centering
\includegraphics{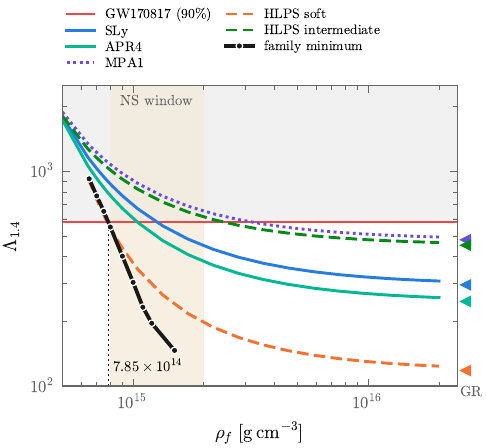}
\caption{Tidal deformability of a $1.4\,M_\odot$ star against $\rho_f$ for five equations of state; arrows on the right give the
general-relativistic values. The black line is the minimum of $\Lambda_{1.4}$ over a soft--stiff family (a polytrope with
adiabatic index $\Gamma_1=1$--$3.5$, then $c_s=1$ from $(1.3$--$4.4)\rho_0$) that follows the lower edge of the chiral-EFT band to $1.1n_0$, has
$M_{\max}\geq2\,M_\odot$, no fold up to the centre of the $2\,M_\odot$ star and both causality conditions. It crosses the GW170817 bound
(red line; grey region excluded) at $\rho_f\simeq7.85\times10^{14}\,\mathrm{g\,cm^{-3}}$, slightly above HLPS soft ($7.8\times10^{14}$),
which has a fold below $6.4\times10^{14}$ and sets the bound for the equations of state tested. HLPS stiff, outside the plot, is
excluded already in general relativity.}
\label{fig:tidal}
\end{figure}

We use three equations of state of Read et al.\ \cite{Read2009} and the three representative equations of state of Hebeler et al.\
\cite{Hebeler2013} (HLPS), which follow the chiral-EFT band up to $1.1\,n_0$ and are extended by piecewise polytropes (soft,
intermediate, stiff). The band at $1.1\,n_0$ spans $P=2.163$--$3.542$~MeV\,fm$^{-3}$ \cite{Hebeler2013,Kurkela2014}. We reproduce the
representatives with the SLy crust fit of Ref.~\cite{Read2009} in place of BPS up to $\rho_0/2$, a single polytrope to $P(1.1n_0)$ at
the lower edge of the band for soft and intermediate and at the upper edge for stiff, and the published polytropic parameters; the stiff
table is truncated at $3.3\rho_0$, which affects $M_{\max}$ but not $R_{1.4}$ or $\Lambda_{1.4}$. The Read fits have
$P(1.1n_0)\simeq2.6$ (APR4) and $3.1$~MeV\,fm$^{-3}$ (SLy, MPA1), inside the band. For $\lambda>0$ the deformation makes stars larger
and more deformable at fixed mass (Table~\ref{tab:radii}, Fig.~\ref{fig:tidal}); deformabilities are computed as in Ref.~\cite{Hinderer2008}.

\begin{table*}[t]
\centering\small
\caption{$R_{1.4}$ [km] / $\Lambda_{1.4}$ in general relativity and for four values of $\rho_f$ [g\,cm$^{-3}$].}
\label{tab:radii}
\begin{tabular}{@{}lccccc@{}}
\toprule
 & GR & $6.5\times10^{14}$ & $10^{15}$ & $2\times10^{15}$ & $5\times10^{15}$\\
\midrule
SLy & 11.71 / 296 & 14.25 / 1142 & 13.25 / 696 & 12.43 / 450 & 11.99 / 349\\
APR4 & 11.32 / 248 & 13.98 / 1039 & 12.90 / 603 & 12.05 / 380 & 11.60 / 293\\
MPA1 & 12.44 / 480 & 14.52 / 1325 & 13.70 / 906 & 13.03 / 652 & 12.66 / 541\\
HLPS soft & 9.92 / 118 & 13.55 / 906 & 11.82 / 373 & 10.72 / 197 & 10.21 / 143\\
HLPS intermediate & 12.24 / 453 & 14.34 / 1255 & 13.50 / 851 & 12.82 / 613 & 12.46 / 509\\
HLPS stiff & 13.52 / 865 & 15.16 / 1754 & 14.52 / 1342 & 13.99 / 1068 & 13.70 / 939\\
\bottomrule
\end{tabular}
\end{table*}

With $\Lambda_{1.4}\leq580$ (GW170817, 90\% \cite{Abbott2018}), a fixed equation of state requires $\rho_f\gtrsim7.8\times10^{14}$ (HLPS
soft), $1.0\times10^{15}$ (APR4), $1.3\times10^{15}$ (SLy), $2.4\times10^{15}$ (HLPS intermediate) and $3.2\times10^{15}$ (MPA1)
g\,cm$^{-3}$, and HLPS stiff is excluded by $\Lambda_{1.4}$ already in general relativity. With $R_{1.4}\lesssim13.5$~km, close to the 90\% upper limit from
GW170817 \cite{Abbott2018}, the thresholds are $(6.6,7.6,8.8,10.0,11.6)\times10^{14}\,\mathrm{g\,cm^{-3}}$ in the same order, and HLPS
stiff ($R_{1.4}=13.52$~km) is marginally excluded already in general relativity; WFF1, whose $P(1.1n_0)=1.8$~MeV\,fm$^{-3}$ lies below the chiral band, gives $6.6\times10^{14}$. The thresholds depend on the
chiral-EFT pressure: across the band the tidal threshold of HLPS soft moves within $(7.8$--$8.3)\times10^{14}$, while that of HLPS
intermediate is $2.4\times10^{15}$ at the lower edge and becomes exclusion in general relativity from the centre of the band upwards.

\paragraph{The degeneracy with the equation of state.}
For a fixed equation of state the tidal deformability is the strongest neutron-star test. It is not robust on its own, because the usual
prior $M_{\max}\geq2\,M_\odot$ is imposed in general relativity, and $\kappa(T)$ raises $M_{\max}$: equations of state softer than those
allowed in general relativity become admissible and lower $\Lambda_{1.4}$. Two causality conditions have to be imposed. The effective
one, $c_{\rm eff}\leq1$, governs perturbations, since the matter obeys $\nabla^\mu(\kappa T_{\mu\nu})=0$; the physical one,
$c_s\leq1$, is the condition on an equation of state derived from a Lorentz-invariant microscopic theory. By
Proposition~\ref{prop:trace}, $c_s^2>c_{\rm eff}^2$ wherever $c_s^2>\frac13$ and $c_s^2>p/e$ (with $\kappa>0$), so the relabelling can hide an acausal equation of state
without curing it. An extension at the lower edge of the band with $\Gamma_1=1$ up to $3\rho_0$ and
$\Gamma_2=6$ above, which made causal has $M_{\max}=1.93\,M_\odot$ in general relativity, gives at $\rho_f=8.5\times10^{14}$ an
effectively causal sequence ($c_{\rm eff}^2\leq0.49$ up to the centre of the $2\,M_\odot$ star) with $M_{\max}=2.14\,M_\odot$ and
$\Lambda_{1.4}=445$, but its physical matter is acausal above $5.3\rho_0$, below that centre at $5.6\rho_0$. Without the causal
correction the same matter reaches $2.17\,M_\odot$ already in general relativity: the coupling does not supply the mass, it hides the
acausality. Softness is also limited by the fold, since soft
matter has large $\Phi$: the same extension folds for $\rho_f<8.0\times10^{14}$. Extensions with $\Gamma_1=1$--$1.5$ up to $(2$--$2.5)\rho_0$ and stiff higher segments give
$\Lambda_{1.4}>580$ at $\rho_f=(6.5$--$7)\times10^{14}$. With both causality conditions, among the equations of state tested the bound
is set by HLPS soft, $\rho_f\gtrsim8\times10^{14}\,\mathrm{g\,cm^{-3}}$.

A systematic scan over a soft--stiff family supports this. The family follows the chiral-EFT band to $1.1n_0$ at its lower edge, centre
and upper edge, continues with a polytrope of adiabatic index $\Gamma_1=1$--$3.5$ up to a transition density $(1.3$--$4.4)\rho_0$, and reaches the
causal limit $c_s=1$ above it. In $\kappa(T)$ soft matter carries more trace and is deformed more, so the minimum lies at
$\Gamma_1\simeq2$--$2.25$ rather than at the softest segment, and always at the lower edge of the band. Requiring
$M_{\max}\geq2\,M_\odot$, no fold up to the centre of the $2\,M_\odot$ star and both causality conditions, the minimum $\Lambda_{1.4}$ over
the family is 923, 768, 651 and 550 at $\rho_f=6.5$, 7, 7.5 and $8\times10^{14}\,\mathrm{g\,cm^{-3}}$; later or softer transitions fold
before reaching $2\,M_\odot$. The minimum crosses 580 at $7.85\times10^{14}$, slightly above HLPS soft ($7.8\times10^{14}$), so no
member of the family lowers the bound set by the equations of state tested: $\Lambda_{1.4}\leq580$ gives
$\rho_f\gtrsim7.8\times10^{14}\,\mathrm{g\,cm^{-3}}$. Strong first-order transitions followed by $c_s=1$ were not tested. We call
$(0.8$--$2)\times10^{15}\,\mathrm{g\,cm^{-3}}$ the \emph{neutron-star window}: below it the linear model is excluded, and above it the shifts
fall below current precision ($\Delta R_{1.4}\lesssim0.7$~km for SLy at $2\times10^{15}$).

\paragraph{Breaking the degeneracy.}
HLPS soft and the minimizing extensions have $c_s^2(2n_0)\simeq0.02$--$0.06$, 0.6--1$\sigma$ below chiral EFT for pure neutron matter at
$2n_0$ ($0.10\pm0.07$ at N$^3$LO \cite{Drischler2020}); SLy and APR4 have 0.15--0.17. The comparison is indicative, since $c_s^2$ in
$\beta$-equilibrium is somewhat lower than in neutron matter. If chiral EFT is trusted up to $2n_0$, HLPS soft is disfavoured as well. At the $1\sigma$ lower value,
$c_s^2(2n_0)\geq0.03$, the minimizing members of the soft--stiff family remain and the bound becomes $7.85\times10^{14}$, essentially
unchanged. At the central value, $c_s^2(2n_0)\geq0.10$,
the minimum $\Lambda_{1.4}$ rises to 614, 549 and 498 at $\rho_f=8$, $8.5$ and $9\times10^{14}\,\mathrm{g\,cm^{-3}}$, and the bound to
$\rho_f\gtrsim8.3\times10^{14}$; among the fixed equations of state inside the band at $1.1n_0$ it is then set by APR4,
$1.0\times10^{15}$. This is the precise sense in which channel 3
requires matter known independently of gravity: the test is the comparison between the trace anomaly computed in chiral EFT, and at high
density in perturbative QCD \cite{Komoltsev2022}, and the trace anomaly inferred from stars, related by the relabelling of
Proposition~\ref{prop:trace}. The chiral-EFT pressure band up to $2n_0$ in $\beta$-equilibrium, perturbative-QCD constraints
\cite{Komoltsev2022} and NICER posteriors would turn this comparison into a statistical bound.

\section{Discussion}
\label{sec:discussion}

\paragraph{Which couplings survive.}
The channels with data constrain different density ranges. In the windows probed at cosmological densities
(Table~\ref{tab:closures}) the local slope $n=d\ln\kappa/d\ln T$ must vanish to $10^{-5}$ or better for the natural closures: the
coupling is flat there. At nuclear densities the linear model requires $\rho_f\gtrsim8\times10^{14}\,\mathrm{g\,cm^{-3}}$, so that
departures stay below $\sim16\%$ at saturation density. Elsewhere the field equations allow any shape. The degeneracy theorem, the
invariance of the trace anomaly and the existence of a fold before any critical surface (Proposition~\ref{prop:fold}) hold for any $\kappa(T)$ (the last one whenever $\kappa$ vanishes at some $T>0$), and branch by branch for $\kappa(R,T)$; the criterion $\Phi=2\rho_f$ and the numerical values of $\rho_f$ are specific to the linear model. A coupling
with $\kappa(T)T$ monotonic and $\kappa_T\leq0$ has no fold for matter with $c_s^2\geq p/e$; if $\kappa T$ is also bounded it keeps the saturation of channel 2. A pure power law in $T$ has a constant slope (a logarithm an approximately constant one) and is restricted by the cosmological bounds to $|n|\lesssim10^{-5}$ at all densities, where it is unobservable elsewhere, whereas a coupling with a threshold, such as one
depending on $\ln(1+T/T_*)$, is flat at cosmological densities and folds, if at all, at a density set by $T_*$. A coupling that departs
from $\kappa_0$ only within a density window is constrained by whichever probe falls inside it.

\paragraph{Closures and the microscopic medium.}
For mixtures the field equations do not determine the closure: the sharing of the exchange among components and whether it creates
particles or heats them. $\kappa(R,T)$ is therefore a family of theories labelled by the closure, and its cosmological predictions are
conditional on it (Sec.~\ref{sec:exchange}). A microscopic model of the medium, in which auxiliary fields with a local action reproduce
the field equations after elimination \cite{Chen2026,Teruel2026Chen}, would fix the closure, and with it a single cosmological
prediction. The closure is thus a prediction pending from the microscopic model, not a free choice of the phenomenologist.

\paragraph{Correlations between sectors.}
A theory with one parameter correlates observables that an uncertain equation of state cannot. In the linear model, visible deviations
in neutron stars ($\rho_f\lesssim2\times10^{15}\,\mathrm{g\,cm^{-3}}$) exclude regular black holes with matter cores below
9--14$\,M_\odot$ for any profile, and below 22--35$\,M_\odot$ for Hayward cores (Sec.~\ref{sec:vacuum}).

\paragraph{Beyond static configurations.}
The bounds of this work come from static configurations and homogeneous backgrounds, where the static exchange vanishes and the
degeneracy of Proposition~\ref{prop:degeneracy} is strongest. Dynamical situations exchange energy with the medium and are largely
unexplored: oscillation modes of neutron stars, the post-merger signal of binary neutron stars, which probes 2--4$\,n_0$, gravitational
collapse towards a fold, inhomogeneous perturbations near folds, and the evolution through the QCD crossover. These are the natural
places to break the degeneracy of channel 3. The susceptibility~\eqref{eq:susceptibility} indicates how. Compressional perturbations change the trace and respond through $\kappa_T$, via the factor $D$ of Proposition~\ref{prop:trace} ($D=(\kappa+T\kappa_T)/\kappa$ for dust), whereas traceless ones, such as the shear stress of the crust, shear viscosity and anisotropic stress, respond with $\kappa$; in the linear model the response along $T_{\mu\nu}$ deviates from $\kappa_0$ by $-\kappa_0T/\rho_f$, twice the deviation $-\kappa_0T/2\rho_f$ of the traceless response. The inertia, however, is relabelled by the same factor $\kappa/\kappa_0$ as the traceless stresses. The effective shear modulus $\mu_{\rm eff}=(\kappa/\kappa_0)\mu$ and the effective enthalpy density $\varepsilon+\pi=(\kappa/\kappa_0)(e+p)$ give a shear speed $v_{\rm sh}^2=\mu_{\rm eff}/(\varepsilon+\pi)=\mu/(e+p)$, and likewise $\eta/(e+p)$ for shear damping, unchanged by the relabelling. The propagation of shear is therefore invariant, as the trace anomaly is (Proposition~\ref{prop:trace}), while the propagation of compression is modified through $D$. The contrast between the two is a test. On a given background, torsional modes of the crust, such as those invoked for the quasi-periodic oscillations of magnetar flares, propagate locally as in general relativity with the physical matter, whereas pressure modes feel $D$. The comparison requires the shear modulus and the sound speed from nuclear physics, so the test belongs to channel 3; the mode frequencies themselves change through the modified background. These statements concern the local response at fixed metric; the full perturbation problem, which includes the response of the metric and the modified background, is left for future work.

\paragraph{A checklist for future work.}
\begin{enumerate}
\item Is the matter barotropic with constant $w$? Then the geometry is that of general relativity with $\varepsilon=\kappa\rho$.
\item Does the observable depend on the physical number, temperature or composition? If not, it is a relabelling.
\item Does the configuration reach a fold, a saturation point or a critical surface? If yes, it carries content beyond general
relativity.
\item Is the equation of state known independently of gravity? If not, deviations are degenerate with it.
\end{enumerate}

\paragraph{Relation to loop quantum cosmology.}
Like effective LQC, the theory reproduces general relativity at low density and departs from it near a critical scale. Here that scale
is bounded by observation rather than fixed at the Planck density \cite{Teruel2026Chen}.

\paragraph{Code availability.}
All the numbers and figures of this work are reproduced by the code supplement \cite{Supplement}, available on Zenodo at \href{https://doi.org/10.5281/zenodo.24781348}{doi:10.5281/zenodo.24781348}.

\paragraph{Use of AI tools.}
The author used AI-based assistants (Claude, Anthropic; ChatGPT, OpenAI) for language editing, consistency checks of the manuscript, and independent verification of derivations, numerical results and code. All results were checked by the author, who takes full responsibility for the content of this work.

\end{document}